\documentclass[bimj,fleqn]{w-art}
\usepackage{times}
\usepackage{w-thm}
\usepackage[authoryear]{natbib}
\theoremstyle{plain}

\theoremstyle{definition}

\usepackage[]{graphicx}
\chardef\bslash=`\\ 

\usepackage{graphicx}
\usepackage{natbib} 
\usepackage{url} 

\usepackage{amsmath}
\usepackage{amssymb}
\usepackage{amsfonts}
\usepackage{multirow}
\usepackage{amsthm}

\usepackage{moreverb,url}

\usepackage{graphicx}
\usepackage{amsmath}
\usepackage{times}
\usepackage{bm}
\usepackage{enumerate}
\usepackage{mathtools}
\usepackage{setspace}
\usepackage{array,booktabs}
\usepackage{tikz}
\usepackage{natbib}
\usepackage{mathtools}
\usepackage{chngcntr}
\usepackage{algorithm}
\usepackage[utf8]{inputenc}
\usepackage{xcolor, soul}
\usepackage{hyperref}
\usepackage{footnote}
\usepackage{enumitem}

\begin{document}
\DOIsuffix{bimj.200100000}
\Volume{52}
\Issue{61}
\Year{2010}
\pagespan{1}{}

\title[MME-IS]{MME-IS: Marginal mean estimation via importance sampling}
\author[Zhan]{Tianyu Zhan\footnote{* Corresponding author: {1 Waukegan Road, North Chicago, IL 60064, USA, \sf{e-mail: tianyu.zhan.stats@gmail.com}. }}\inst{,1}} 
\address[\inst{1}]{Data and Statistical Sciences, AbbVie.}
\author[Gu]{Yihua Gu\inst{1}}

\Receiveddate{zzz} \Reviseddate{zzz} \Accepteddate{zzz} 

\begin{abstract}
Motivated by objectives or scientific questions of interest, one is usually interested in the conditional mean at the subgroup or subject level given covariate information, or the marginal mean at a population level. One approach is to apply a parametric model for the conditional mean, and then conduct numerical integration over the target population to obtain the marginal mean. This approach can be improved in two ways: by making the conditional mean estimator robust to model misspecification, and by improving the efficiency of the numerical approximation of the marginal mean. In this work, we propose MME-IS (Marginal Mean Estimation via Importance Sampling), a two-step approach that first estimates the conditional mean without parametric assumptions and then approximates the marginal mean using importance sampling. Simulation studies demonstrate appealing features of MME-IS as compared to some alternatives. We further apply MME-IS to a real clinical trial on weight management to support endpoint development. The proposed method is broadly applicable to problems that require robust, accurate, and efficient estimation of a parameter of interest aligned with the study objectives.
\end{abstract}

\maketitle                   






\section{Introduction}
\label{sec:intro}

For a specific real-world problem, the first important task is to accurately define the scientific question of interest. Taking a clinical trial as an example, ICH E9 (R1) addendum from the International Council of Harmonization (ICH) emphasized the importance of properly defining estimands based on trial objectives \citep{iche9}. The parameter of interest may be either the subgroup-specific conditional mean or the marginal mean on a population level \citep{fdaguidance}. The marginal mean is able to assess the potential generalizability of results to a broader or different population \citep{wang2017generalizability, lee2023improving}. Such a feature is important to inform the robustness of conclusions, and also stimulates other insights, for example, indirect comparison with findings from another clinical trial \citep{signorovitch2012matching}.

A typical workflow of obtaining the marginal mean is to first estimate the conditional mean based on observed data, and then conduct numerical integration on the population of interest \citep{fdaguidance, lindsey1998appropriateness, wei2024conditional}. There are some potential improvements to this strategy. For the first step of approximating the conditional mean, a popular approach is to directly conduct modeling based on parametric assumptions, such as a linear term of covariates in the linear regression model for continuous outcomes, the generalized linear model for binary outcomes, or the Cox proportional hazard model for survival outcomes \citep{wei2024conditional, nagelkerke2000estimating, ford2002role, little2009comparison}. However, model assumptions are subject to misspecification, and potential goodness-of-fit tests to inform model assumptions may be unstable based on data with finite sample sizes. On the second step of obtaining the marginal mean, it is often important to reduce variance while maintaining accuracy for estimators based on numerical integration methods. The feature with increased efficiency is critical to the decision-making for the next steps.

Motivated by the above, we propose MME-IS (Marginal Mean Estimation via Importance Sampling) method to approximate the marginal mean for a parameter of interest on a targeted population. It has a first step of estimating the conditional mean adjusted for some covariates based on a working model with B-splines \citep{de1978practical, hastie1990generalized, marsh2001spline, fahrmeir2013regression}. This strategy is more robust to potential mis-specification of parametric assumptions. The specific choice with B-splines can be substituted by other robust estimation methods for finite samples, such as support vector machines \citep{boser1992training}. In the second step, a typical approach is to conduct Monte Carlo integration of the estimated conditional mean to numerically approximate the marginal mean on the targeted population \citep{fdaguidance, lindsey1998appropriateness, wei2024conditional, van2020marginal}. As an alternative, our proposed MME-IS leverages the Importance Sampling (IS) technique \citep{mcbook} to generate samples from another distribution to reduce the variance, while also ensuring accuracy, of the final estimated marginal mean. 

This article is organized as follows. In Section \ref{sec:cond}, we illustrate the estimation of the conditional mean based on a working model with B-splines. Section \ref{sec:mar} reviews the traditional Direct Sampling (DS) approach to estimate the marginal mean, and demonstrates our proposed MME-IS with Importance Sampling (IS) to increase efficiency. Simulation studies are conducted in Section \ref{sec:sim} to showcase the satisfactory performance of MME-IS. In Section \ref{sec:real}, we apply MME-IS to a clinical trial in weight management to assist endpoint development. Concluding remarks are provided in Section \ref{sec:disc}

\section{Conditional Mean Estimation}
\label{sec:cond}

Suppose that data with $K$ replicates are obtained from a potential data source of a Phase 2 clinical trial. For subject $k$, $k = 1, ..., K$, define $y_k$ as a scalar outcome and $\boldsymbol{x}_k = (x_{k, 1}, ..., x_{k, M})$ as a vector of $M$ covariates. For illustration, we assume that $y_k$ is a continuous variable and follows a model of
\begin{equation}
	\label{equ:cond}
	y_k = c(\boldsymbol{x}_k, \boldsymbol{\eta}) + \epsilon_k,
\end{equation}
where $c(\cdot)$ is an unknown function, $\boldsymbol{\eta}$ is a vector of parameters, and $\epsilon_k \sim \mathcal{N}\left(0, \sigma^2\right)$ with variance $\sigma^2$. The outcome $y_k$ in (\ref{equ:cond}) can be readily generalized to other types, e.g., a binary variable with a logit link function. 

The objective of this section is to approximate the conditional mean $c(\boldsymbol{x}; \boldsymbol{\eta})$ that depends on covariates $\boldsymbol{x}$. Since $c(\cdot)$ has an unknown and non-linear functional form, we approximate it using the following working model with B-splines \citep{de1978practical, hastie1990generalized, marsh2001spline, fahrmeir2013regression},
\begin{equation}
	\label{eq:bs}
	\widetilde{c}(\boldsymbol{x}; u, d,  \boldsymbol{\gamma}) = \sum_{m=1}^M\sum_{j=1}^{u+d+1}\gamma_{m,j} B^d_{m, j} \left(x_{m} \right),
\end{equation}
where $u$ is the number of internal knots, $d$ is the degree, $\gamma_{m, j}$ is the coefficient for the $j$th B-spline basis $B^d_{m, j} \left(x_{m} \right)$ of degree $d$ for the $m$th covariate $x_{m}$ \citep{de1978practical}, and $\boldsymbol{\gamma}$ is the stack of all $\gamma$ parameters. Given observed data $\left\{y_k, \boldsymbol{x}_k \right\}_{k=1}^K$ and hyperparameters $u$ and $d$, we compute $\widehat{\boldsymbol{\gamma}}$ as the least squares estimate of $\boldsymbol{\gamma}$ in (\ref{eq:bs}). To choose proper values of $u$ and $d$, we conduct cross-validation based on several sets of candidates \citep{hastie2009elements, zhan2025semiparametric}. 

We use $\widetilde{c}(\boldsymbol{x}; u, d,  \widehat{\boldsymbol{\gamma}})$ as an estimate of $\widetilde{c}(\boldsymbol{x}; u, d,  \boldsymbol{\gamma})$ in (\ref{eq:bs}) to approximate $c(\boldsymbol{x}, \boldsymbol{\eta})$ in (\ref{equ:cond}). There are many other choices, such as P-splines with penalties \citep{eilers1996flexible, pya2015shape}, support vector machines \citep{boser1992training}, etc. Our framework is general in the sense that other approximation methods can be leveraged. Additional feasibility assessment may be conducted to select a proper method for a particular problem.

\section{Marginal Mean Estimation}
\label{sec:mar}

In this section, we consider the marginal mean $\mu(\boldsymbol{\eta})$ defined as,
\begin{equation}
	\label{equ:mar}
	\mu(\boldsymbol{\eta}) = \int c\left(\widetilde{\boldsymbol{x}}, \boldsymbol{\eta}\right) p\left(\widetilde{\boldsymbol{x}}\right) d\widetilde{\boldsymbol{x}},
\end{equation}
where $c\left(\widetilde{\boldsymbol{x}}, \boldsymbol{\eta}\right)$ is the true conditional mean in (\ref{equ:cond}) and $p(\cdot)$ is the probability mass or density function of covariate vector $\widetilde{\boldsymbol{x}}$. This $\mu(\boldsymbol{\eta})$ is the true marginal mean. Of note, the distribution $p$ of $\widetilde{\boldsymbol{x}}$ is not necessarily the same as the one to generate $\left\{\boldsymbol{x}_k \right\}_{k=1}^K$ in Section \ref{sec:cond}. For example, the parameter of interest $\mu(\boldsymbol{\eta})$ in (\ref{equ:mar}) is anchored to a Phase 3 clinical trial with a study population that is different from the population from a previous Phase 2 trial to estimate the conditional mean in (\ref{equ:cond}). 

We utilize $B$ samples of $\widetilde{\boldsymbol{x}}_b$ ($b = 1, ..., B$) from the distribution $p$ to estimate $\mu(\boldsymbol{\eta})$ in (\ref{equ:mar}). Here are some approaches to obtain such samples: 

1. Simulate $\left\{\widetilde{\boldsymbol{x}}_b\right\}_{b=1}^B$ based on known, or assumed, or approximated distribution $p$ for $\widetilde{\boldsymbol{x}}$.

2. Draw $\left\{\widetilde{\boldsymbol{x}}_b\right\}_{b=1}^B$ based on nonparametric Bootstrap from a set of observed data $\widetilde{\boldsymbol{x}}$.

\subsection{Direct Sampling (DS)}
\label{sec:DS}

A standard approach to estimate $\mu(\boldsymbol{\eta})$ in (\ref{equ:mar}) by $\left\{\widetilde{\boldsymbol{x}}_b\right\}_{b=1}^B$ is the Direct Sampling (DS). The corresponding estimator $\widehat{\mu}_{DS}(\boldsymbol{\eta})$ is computed as,
\begin{equation}
	\label{equ:DS}
	\widehat{\mu}_{DS}(\boldsymbol{\eta}) = \frac{1}{B} \sum_{b=1}^B \widetilde{c}\left(\widetilde{\boldsymbol{x}}_b; u, d,  \widehat{\boldsymbol{\gamma}}\right),
\end{equation}
where $\widetilde{c}\left(\widetilde{\boldsymbol{x}}; u, d,  \widehat{\boldsymbol{\gamma}}\right)$ is the estimated conditional mean with B-splines in (\ref{eq:bs}) for the true conditional mean $c\left(\widetilde{\boldsymbol{x}}, \boldsymbol{\eta}\right)$. 

\begin{figure}[h]
		\centering
		\includegraphics[width=0.8\linewidth]{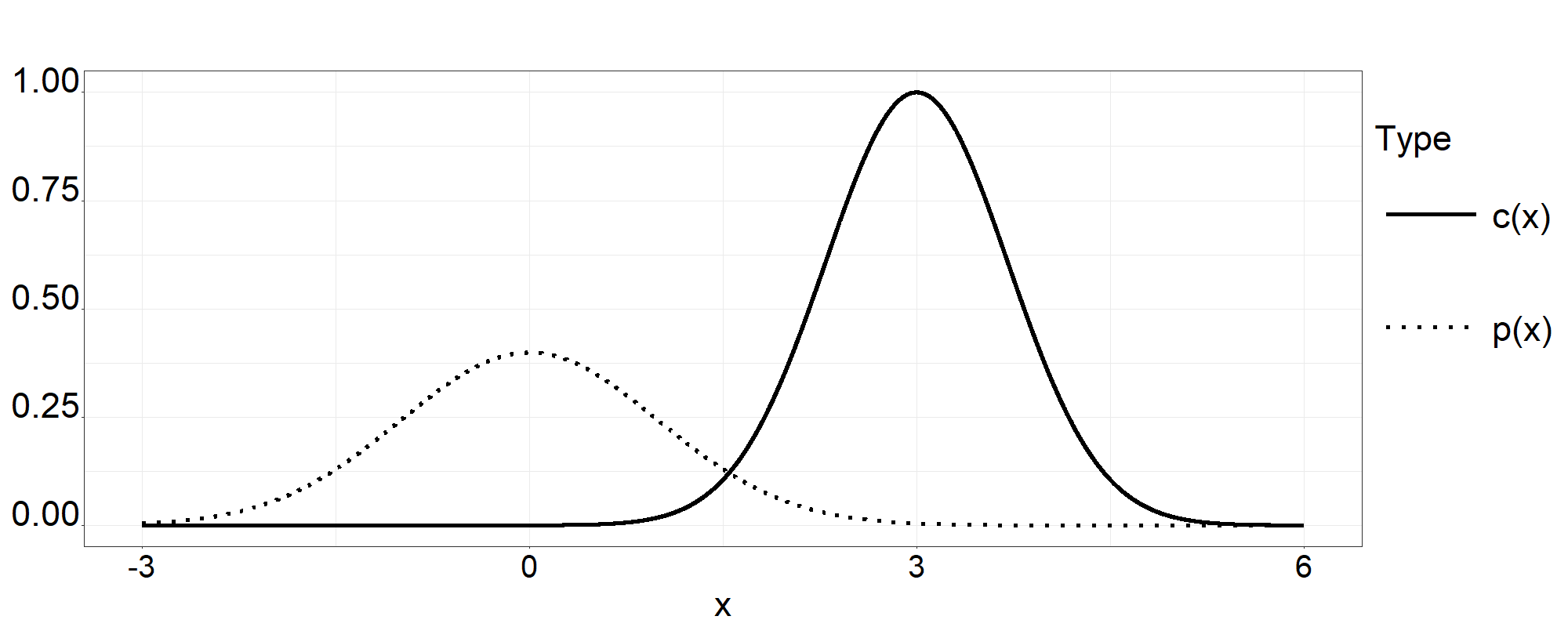}
		\caption{The targeted distribution $p = \mathcal{N}(0, 1)$ and the targeted function $c(x) = \exp\left[{-(x-3)^2} \right]$.}
		\label{fig:demo_1}
\end{figure}

However, this direct estimator may be inefficient for estimating the true marginal mean. Consider a toy example with the conditional mean $c(x) = \exp\left[{-(x-3)^2} \right]$ and the standard normal distribution $\mathcal{N}(0, 1)$ with a mean of zero and a standard deviation of one as the targeted distribution function $p$ to generate data $x$. As visualized in Figure \ref{fig:demo_1}, the targeted function $c(x)$ is centered around $3$, while the upper tail of the cumulative distribution function of $x$ is close to zero when $x \geq 3$. Therefore, among all $B$ samples of $\left\{\widetilde{{x}}_b\right\}_{b=1}^B$, there are very few data points around $3$, which is the peak of the target function $c(x) = \exp\left[{-(x-3)^2} \right]$. The Direct Sampling (DS) approach can be inefficient or have a large variance when estimating the true marginal mean $\mu = \int c(x)p(x)dx$ \citep{mcbook}.

\begin{figure}[h]
		\centering
		\includegraphics[width=0.8\linewidth]{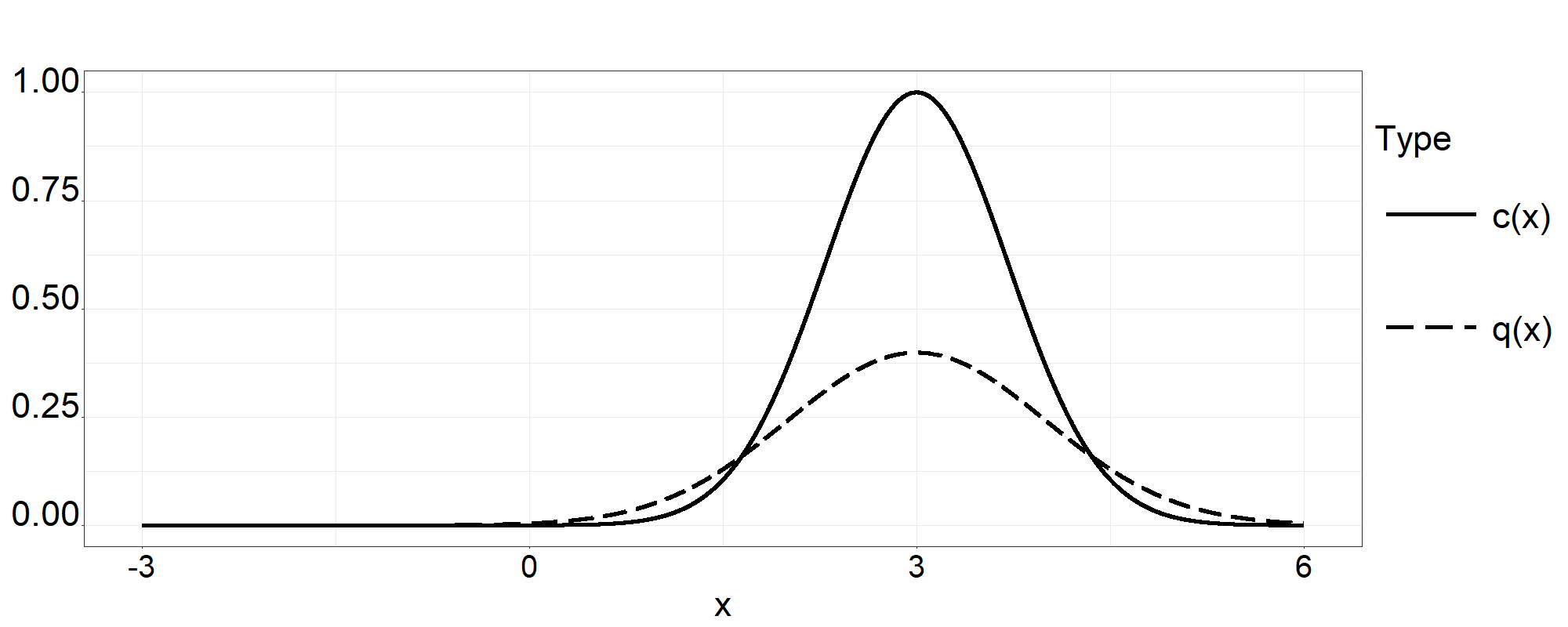}
		\caption{The importance distribution $q = \mathcal{N}(3, 1)$ and the targeted function $c(x) = \exp\left[{-(x-3)^2} \right]$.}
		\label{fig:demo_2}
\end{figure}


\subsection{Importance Sampling (IS)}
\label{sec:IS}

In this section, we leverage the Importance Sampling (IS) technique \citep{mcbook} to improve the Direct Sampling (DS). Its general idea is to express the true marginal mean in (\ref{equ:mar}) as follows,
\begin{equation*}
	\mu(\boldsymbol{\eta}) = \int c\left(\widetilde{\boldsymbol{x}}, \boldsymbol{\eta}\right) p\left(\widetilde{\boldsymbol{x}}\right) d\widetilde{\boldsymbol{x}} = \int \left[ \frac{c\left(\widetilde{\boldsymbol{x}}, \boldsymbol{\eta}\right) p\left(\widetilde{\boldsymbol{x}}\right)}{q\left(\widetilde{\boldsymbol{x}}\right)} \right] q\left(\widetilde{\boldsymbol{x}}\right) d\widetilde{\boldsymbol{x}},
\end{equation*}
where $q(\cdot)$ is the importance distribution, and $q\left(\widetilde{\boldsymbol{x}}\right)>0$ whenever $c\left(\widetilde{\boldsymbol{x}}, \boldsymbol{\eta}\right) \times p\left(\widetilde{\boldsymbol{x}}\right)\neq 0$ \citep{mcbook}. To estimate the marginal mean $\mu$, DS in Section \ref{sec:DS} directly averages the conditional mean $c$ based on data simulated from the targeted distribution $p$, while IS uses data from the importance distribution $q$ that are normalized by the likelihood ratio $p(x)/q(x)$. 

Now, let's revisit the toy example. Suppose that we choose the importance distribution $q$ as a normal distribution $\mathcal{N}(3, 1)$ with a mean of $3$ and a standard deviation of $1$. Figure \ref{fig:demo_2} demonstrates that most data generated from $q$ has larger values of the targeted function $c$. Simulations further showcase the efficiency gain of IS: its variance is only about $10\%$ of the DS variance. 

The next question is how to properly choose an importance distribution $q$ to achieve the efficiency gain. In practical problems, it is challenging to rely only on domain knowledge based on the multiple-dimensional covariates $\widetilde{\boldsymbol{x}}$ and the complex functional form of the conditional mean $c\left(\widetilde{\boldsymbol{x}}, \boldsymbol{\eta}\right)$. In general, the density $q^*$ proportional to $\left|c\left(\widetilde{\boldsymbol{x}}, \boldsymbol{\eta}\right) \right| p\left(\widetilde{\boldsymbol{x}}\right)$ minimizes the variance of the IS estimator \citep{kahn1953methods, mcbook}. The normalizing constant for $q^*$ is defined as, 
\begin{equation}
	\label{equ:A}
	A = \int \left|c\left(\widetilde{\boldsymbol{x}}, \boldsymbol{\eta}\right) \right| p\left(\widetilde{\boldsymbol{x}}\right) dx.
\end{equation}
We estimate $A$ by $\widehat{A}$ using numerical integration with $\widetilde{c}(\boldsymbol{x}; u, d,  \widehat{\boldsymbol{\gamma}})$ in (\ref{eq:bs}) to estimate $c\left(\widetilde{\boldsymbol{x}}, \boldsymbol{\eta}\right)$. 

Let $\left\{\widetilde{\boldsymbol{x}}^*_b\right\}_{b=1}^B$ be $B$ replicates of samples drawn from this importance distribution $q^*$, with details in Step 2 of Algorithm \ref{alg_METAL}. We calculate $\widehat{\mu}_{IS}(\boldsymbol{\eta})$ with IS to estimate the true marginal mean in (\ref{equ:mar}),
\begin{equation}
	\label{equ:IS}
	\widehat{\mu}_{IS}(\boldsymbol{\eta}) = \frac{1}{B} \sum_{b=1}^B \frac{\widetilde{c}\left(\widetilde{\boldsymbol{x}}^*_b; u, d,  \widehat{\boldsymbol{\gamma}}\right) p(\widetilde{\boldsymbol{x}}^*_b)}{q^*(\widetilde{\boldsymbol{x}}^*_b)},
\end{equation}
where $\widetilde{c}\left({\boldsymbol{x}}; u, d,  \widehat{\boldsymbol{\gamma}}\right)$ is the estimated conditional mean in Section \ref{sec:cond}, $q^*(\boldsymbol{x}) =  \left|\widetilde{c}\left({\boldsymbol{x}}; u, d,  \widehat{\boldsymbol{\gamma}}\right) \right| p\left({\boldsymbol{x}}\right) / \widehat{A} $ is the density function for the importance distribution, and $p(\boldsymbol{x})$ is the density function for the targeted distribution $p$. If $p(\boldsymbol{x})$ is unknown, then it will be substituted by the estimated density function based on data from the targeted distribution. 

In the next Algorithm \ref{alg_METAL}, we summarize the overall workflow of our proposed MME-IS method to estimate both the conditional mean in \ref{equ:cond} and the marginal mean in (\ref{equ:mar}). 

\begin{algorithm}
	\caption{MME-IS to estimate the conditional mean and the marginal mean.}
	\label{alg_METAL}
	\begin{tabbing}
		1. Estimate the conditional mean $c(\boldsymbol{x}, \boldsymbol{\eta})$ in (\ref{equ:cond}) by B-splines in Section \ref{sec:cond}. \\
		\quad 1.1. Obtain observed data $\left\{y_k, \boldsymbol{x}_k \right\}_{k=1}^K$ with a sample size of $K$. \\
		\quad 1.2. Conduct cross-validation to select values of hyperparameters $u$ and $d$ from candidates \\
		\quad\quad\quad for the working model $\widetilde{c}(\boldsymbol{x}; u, d,  \boldsymbol{\gamma})$ in (\ref{eq:bs}) with B-splines. \\
		\quad 1.3. Fit the model with selected hyperparameters and all data to obtain $\widetilde{c}(\boldsymbol{x}; u, d,  \widehat{\boldsymbol{\gamma}})$ as \\
		\quad\quad\quad an estimate of the conditional mean $c(\boldsymbol{x}, \boldsymbol{\eta})$ in (\ref{equ:cond}). \\
		\\
		2. Estimate the marginal mean $\mu(\boldsymbol{\eta})$ in (\ref{equ:mar}) based on Importance Sampling (IS) in Section \ref{sec:IS}. \\
		\quad 2.1. Simulate $B$ independent samples $\left\{r_b \right\}_{b=1}^B$ from the uniform distribution within $0$ and $1$. \\ 
		\quad 2.2. Obtain the density function of the importance distribution $q^*$ as $\left|\widetilde{c}\left({\widetilde{\boldsymbol{x}}}; u, d,  \widehat{\boldsymbol{\gamma}}\right) \right| p\left(\widetilde{\boldsymbol{x}}\right) / \widehat{A}$, \\
		\quad\quad\quad where $\widehat{A}$ is an estimator of the normalizing constant $A$ in (\ref{equ:A}), and obtain the corresponding \\
		\quad\quad\quad cumulative distribution function as $\text{CDF}(\widetilde{\boldsymbol{x}})$. \\
		\quad 2.3. Obtain $\left\{\widetilde{\boldsymbol{x}}^*_b\right\}_{b=1}^B$ from the importance distribution $q^*$ based on the transformation of \\
		\quad\quad\quad $\left\{r_b \right\}_{b=1}^B$ from the inverse of the cumulative distribution function $\text{CDF}(\widetilde{\boldsymbol{x}})$. \\
		\quad 2.4. Calculate $\widehat{\mu}_{IS}(\boldsymbol{\eta})$ in (\ref{equ:IS}) to estimate the true marginal mean $\mu(\boldsymbol{\eta})$ in (\ref{equ:mar}).
	\end{tabbing}
\end{algorithm}

\section{Simulation Studies}
\label{sec:sim}

In this section, we conduct simulations to evaluate the performance of our proposed MME-IS and some comparators to estimate the conditional mean in Section \ref{sec:sim_cond} and the marginal mean in Section \ref{sec:sim_mar}.

\subsection{Conditional Mean Estimation}
\label{sec:sim_cond}

Suppose that the Phase 2 study or the available data source has a sample size of $K = 80$ or $120$. We assume that standardized covariates $\left\{x_k \right\}_{k=1}^K$ are independently drawn from a normal distribution with a mean of $l$ and a standard deviation of $1$. The mean parameter $l$ takes a value of either $0$ or $0.5$. These values are for illustrative purposes. We assume that the true conditional mean $c(x)$ with no nuisance parameter $\boldsymbol{\eta}$ in (\ref{equ:cond}) has several varying functional forms:
\begin{itemize}
	\item M1: $c(x) = -0.1x + 1$;
	\item M2: $c(x) = \left[\sin(4x)+1 \right]/2$;
	\item M3: $c(x) = 1/ \left[1+\exp(-10x) \right]$;
	\item M4: $c(x) = \Phi(4x)$,
\end{itemize}
where $\Phi(\cdot)$ is the cumulative distribution function of a standard normal distribution. Section \ref{sec:real} considers a setting with $\boldsymbol{\eta}$. The outcomes $\left\{y_k \right\}_{k=1}^K$ in (\ref{equ:cond}) are generated based on model (\ref{equ:cond}) with $\sigma = 0.1\times \mu$ for the standard deviation of error terms, where $\mu$ is the marginal mean introduced in the next sub-section. The number of simulation iterations is $100,000$. 

For our proposed MME-IS, we follow Step 1 in Algorithm \ref{alg_METAL} and Section \ref{sec:cond} to estimate $c(x)$ with B-splines. In cross-validation for tuning hyperparameters, we consider 4 candidate sets based on a combination of $u = 10, 20$ and $d = 3, 5$. Two other alternative methods are also evaluated. The first approach is the simple linear regression, denoted by ``SLR''. This represents a generic class of model-based approaches with parametric assumptions, which may be mis-specified. The second method is support vector machines (SVM) \citep{boser1992training}, which is more robust to model misspecification. Similar to MME-IS, we also implement cross-validation to choose the gamma parameter and the cost of constraints violation parameter from 4 candidates: a combination of $\text{gamma} = 1, 2$ and $\text{cost} = 1, 2$. In the Supplementary Material, we also evaluate the performance of Generalized Random Forests (GRF)\citep{ath2019}, GLM with Lasso or Elasticnet Regularization (GLMNET) \citep{friedman2010regularization} and XGBoost \citep{chen2016xgboost}. 

Table \ref{tab:sim_cond_bias} presents the bias of three methods when estimating the conditional mean $c(-0.5)$ and $c(1)$ under a total of 16 scenarios based on a combination of $K = 80, 120$, $l = 0, 0.5$ and four varying functional forms of $c(x)$. MME-IS has the best performance with the smallest absolute value of bias across all scenarios. SVM also has a good performance, but its bias is slightly worse than MME-IS under M2 and M3. SLR relies heavily on the correct model assumption, and has a relatively large bias when the model assumption is mis-specified (M2, M3 and M4). When it comes to mean squared error (MSE) in Table \ref{tab:sim_cond_MSE}, both MME-IS and SVM have satisfactory performance. Overall, MME-IS has the smallest absolute bias as compared to comparators across all simulation scenarios that are evaluated, and demonstrates a relatively small MSE. 

We do not claim that the spline-based method in MME-IS is superior to other alternatives. The framework of MME-IS is general in the sense that other conditional effect estimation methods can be utilized. For example, if there is a strong justification to show that the conditional effect follows the functional form in M3, then we may leverage SVM in MME-IS because of its slightly smaller MSE compared with the spline-based method in Section \ref{sec:cond}. 

\begin{table}[ht]
	\centering
	\begin{tabular}{ccccccccc}
		\hline
		&  &  & \multicolumn{3}{c}{$c(-0.5)$} & \multicolumn{3}{c}{$c(1)$} \\
		\cmidrule(lr){4-6} \cmidrule(lr){7-9}
		$K$ & $l$ & $c(x)$ & MME-IS & SLR & SVM & MME-IS & SLR & SVM \\
		\hline
80 & 0 & M1 & $|$b$|$$<$0.01 & $|$b$|$$<$0.01 & $|$b$|$$<$0.01 & $|$b$|$$<$0.01 & $|$b$|$$<$0.01 & $|$b$|$$<$0.01 \\
&  & M2 & $|$b$|$$<$0.01 & 0.45 & 0.01 & $|$b$|$$<$0.01 & 0.38 & 0.02 \\
&  & M3 & $|$b$|$$<$0.01 & 0.29 & -0.03 & $|$b$|$$<$0.01 & -0.10 & -0.02 \\
&  & M4 & $|$b$|$$<$0.01 & 0.28 & $|$b$|$$<$0.01 & $|$b$|$$<$0.01 & -0.11 & $|$b$|$$<$0.01 \\
\\
& 0.5 & M1 & $|$b$|$$<$0.01 & $|$b$|$$<$0.01 & $|$b$|$$<$0.01 & $|$b$|$$<$0.01 & $|$b$|$$<$0.01 & $|$b$|$$<$0.01 \\
&  & M2 & $|$b$|$$<$0.01 & 0.46 & 0.02 & $|$b$|$$<$0.01 & 0.38 & 0.01 \\
&  & M3 & -0.01 & 0.33 & -0.03 & $|$b$|$$<$0.01 & -0.13 & -0.01 \\
&  & M4 & $|$b$|$$<$0.01 & 0.32 & $|$b$|$$<$0.01 & $|$b$|$$<$0.01 & -0.14 & $|$b$|$$<$0.01 \\
\\
120 & 0 & M1 & $|$b$|$$<$0.01 & $|$b$|$$<$0.01 & $|$b$|$$<$0.01 & $|$b$|$$<$0.01 & $|$b$|$$<$0.01 & $|$b$|$$<$0.01 \\
&  & M2 & $|$b$|$$<$0.01 & 0.45 & 0.01 & $|$b$|$$<$0.01 & 0.38 & 0.01 \\
&  & M3 & $|$b$|$$<$0.01 & 0.30 & -0.03 & $|$b$|$$<$0.01 & -0.10 & -0.02 \\
&  & M4 & $|$b$|$$<$0.01 & 0.28 & -0.01 & $|$b$|$$<$0.01 & -0.11 & $|$b$|$$<$0.01 \\
\\
& 0.5 & M1 & $|$b$|$$<$0.01 & $|$b$|$$<$0.01 & $|$b$|$$<$0.01 & $|$b$|$$<$0.01 & $|$b$|$$<$0.01 & $|$b$|$$<$0.01 \\
&  & M2 & $|$b$|$$<$0.01 & 0.46 & 0.01 & $|$b$|$$<$0.01 & 0.38 & 0.01 \\
&  & M3 & $|$b$|$$<$0.01 & 0.33 & -0.03 & $|$b$|$$<$0.01 & -0.13 & -0.01 \\
&  & M4 & $|$b$|$$<$0.01 & 0.32 & -0.01 & $|$b$|$$<$0.01 & -0.14 & $|$b$|$$<$0.01 \\
		\hline
	\end{tabular}
	\caption{Bias $b$ of estimating the conditional mean $c(x)$ by three methods. The proposed MME-IS has the smallest absolute bias $|b|$ across all scenarios. }
	\label{tab:sim_cond_bias}
\end{table}


\begin{table}[ht]
	\centering
	\begin{tabular}{ccccccccc}
		\hline
		&  &  & \multicolumn{3}{c}{$c(-0.5)$} & \multicolumn{3}{c}{$c(1)$} \\
		\cmidrule(lr){4-6} \cmidrule(lr){7-9}
		$K$ & $l$ & $c(x)$ & MME-IS & SLR & SVM & MME-IS & SLR & SVM \\
		\hline
80 & 0 & M1 & 0.0018 & 0.0002 & 0.0007 & 0.0019 & 0.0003 & 0.0009 \\
&  & M2 & 0.0006 & 0.2084 & 0.0004 & 0.0010 & 0.1470 & 0.0008 \\
&  & M3 & 0.0005 & 0.0879 & 0.0012 & 0.0005 & 0.0125 & 0.0007 \\
&  & M4 & 0.0004 & 0.0801 & 0.0003 & 0.0005 & 0.0134 & 0.0004 \\
\\
& 0.5 & M1 & 0.0019 & 0.0003 & 0.0009 & 0.0018 & 0.0002 & 0.0007 \\
&  & M2 & 0.0010 & 0.2104 & 0.0009 & 0.0006 & 0.1453 & 0.0003 \\
&  & M3 & 0.0006 & 0.1129 & 0.0015 & 0.0005 & 0.0189 & 0.0004 \\
&  & M4 & 0.0005 & 0.1028 & 0.0004 & 0.0004 & 0.0201 & 0.0003 \\
\\
120 & 0 & M1 & 0.0012 & 0.0001 & 0.0005 & 0.0012 & 0.0002 & 0.0006 \\
&  & M2 & 0.0004 & 0.2077 & 0.0002 & 0.0007 & 0.1460 & 0.0004 \\
&  & M3 & 0.0003 & 0.0879 & 0.0011 & 0.0003 & 0.0121 & 0.0005 \\
&  & M4 & 0.0003 & 0.0802 & 0.0002 & 0.0003 & 0.0132 & 0.0003 \\
\\
& 0.5 & M1 & 0.0012 & 0.0002 & 0.0006 & 0.0012 & 0.0001 & 0.0005 \\
&  & M2 & 0.0007 & 0.2095 & 0.0004 & 0.0004 & 0.1445 & 0.0002 \\
&  & M3 & 0.0004 & 0.1124 & 0.0015 & 0.0003 & 0.0189 & 0.0003 \\
&  & M4 & 0.0003 & 0.1026 & 0.0003 & 0.0003 & 0.0201 & 0.0002 \\
		\hline
	\end{tabular}
	\caption{Mean squared error (MSE) of estimating the conditional mean $c(x)$ by three methods. The proposed MME-IS has the smallest MSE across all scenarios. }
	\label{tab:sim_cond_MSE}
\end{table}

\subsection{Marginal Mean Estimation}
\label{sec:sim_mar}

On the marginal mean $\mu = \int c(x)p(x)dx$ in (\ref{equ:mar}), we consider the targeted distribution $p$ as a standard normal distribution with a mean of $0$ and a standard deviation of $1$. Its mean of $0$ can be different from the specified mean $l$ of the Phase 2 trial in Section \ref{sec:sim_cond}, e.g., when $l \neq 0$. To reflect a practical setting, we assume $p$ is unknown and estimate its density as $\widehat{p}$ based on Phase 3 data $\left\{\widetilde{x}_k \right\}_{k=1}^N$ with $N = 200$ that are drawn from $p$. 

To implement MME-IS in Step 2 of Algorithm \ref{alg_METAL} for the marginal mean, we first estimate the normalizing constant $A$ in (\ref{equ:A}) based on numerical integration from $x = -10$ to $10$ with $1,000$ segments. The density function and the cumulative distribution function of the importance sampling distribution $q^*$ are estimated based on numerical approximation from $x = -10$ to $10$ with $10,000$ segments. 

Table \ref{tab:sim_marg} shows that both the estimator $\widehat{\mu}_{IS}$ in (\ref{equ:IS}) of MME-IS and the estimator $\widehat{\mu}_{DS}$ in (\ref{equ:DS}) of DS have small absolute bias of estimating the marginal mean $\mu$. The Relative Efficiency (RE) of $\widehat{\mu}_{IS}$ versus $\widehat{\mu}_{DS}$ is defined as the ratio between the inverse of their MSEs. REs across most scenarios are greater than $1$, and can be about $3$ when $l=0$ and $c(x) = M_2$ (Table \ref{tab:sim_marg}). Under two settings with $l=0$ and $c(x) = M_1$, REs are slightly smaller than 1 at $0.97$ and $0.98$. This is due to numerical errors of MME-IS in approximating the optimal importance distribution of $q^*$ in IS. Overall, these results indicate that $\widehat{\mu}_{IS}$ from MME-IS is generally more efficient than $\widehat{\mu}_{DS}$. 

\begin{table}[ht]
	\centering
	\begin{tabular}{cccccc}
		\hline
		& & & \multicolumn{2}{c}{Bias} & \\
		\cmidrule(lr){4-5}
		$K$ & $l$ & $c(x)$ & MME-IS & DS & Relative Efficiency (RE) \\
		\hline
80 & 0 & M1 & 0.001 & $|$b$|$$<$0.001 & 0.96 \\
&  & M2 & 0.001 & $|$b$|$$<$0.001 & 2.37 \\
&  & M3 & 0.001 & $|$b$|$$<$0.001 & 1.11 \\
&  & M4 & 0.001 & $|$b$|$$<$0.001 & 1.08 \\
\\
& 0.5 & M1 & -0.006 & -0.006 & 0.93 \\
&  & M2 & -0.002 & -0.003 & 1.59 \\
&  & M3 & 0.009 & 0.007 & 1.01 \\
&  & M4 & 0.008 & 0.007 & 0.99 \\
\\
120 & 0 & M1 & 0.001 & $|$b$|$$<$0.001 & 0.97 \\
&  & M2 & 0.001 & $|$b$|$$<$0.001 & 2.85 \\
&  & M3 & 0.001 & $|$b$|$$<$0.001 & 1.15 \\
&  & M4 & 0.001 & $|$b$|$$<$0.001 & 1.12 \\
\\
& 0.5 & M1 & -0.003 & -0.004 & 0.93 \\
&  & M2 & $|$b$|$$<$0.001 & $|$b$|$$<$0.001 & 1.95 \\
&  & M3 & 0.005 & 0.004 & 1.07 \\
&  & M4 & 0.005 & 0.004 & 1.05 \\
		\hline
	\end{tabular}
	\caption{Bias of the estimator $\widehat{\mu}_{IS}$ in (\ref{equ:IS}) of MME-IS and the estimator $\widehat{\mu}_{DS}$ in (\ref{equ:DS}) of DS to estimate the marginal mean $\mu$, and the Relative Efficiency (RE) which is defined as the ratio between the MSE of DS versus the MSE of MME-IS. MME-IS is more efficient than DS supported by the observation that all REs are larger than 1. } 
	\label{tab:sim_marg}
\end{table}

\section{Application to a Clinical Trial of Weight Management}
\label{sec:real}

In this case study, we apply our proposed MME-IS approach to a clinical trial in weight management for patients with obesity. This trial has a sample size of $K = 185$. Data from patients who received placebo were obtained via the Historical Trial Data (HTD) Sharing Initiative of TransCelerate BioPharma. We do not analyze patient-level demographic information and do not disclose the trial sponsor's name to ensure the confidentiality of patient information.

We consider the parameter of interest $\mu(\eta)$ as a contrast or the difference between marginal means $\mu_1(\eta)$ and $\mu_2(\eta)$,
\begin{equation*}
\mu(\eta) = \mu_1(\eta) - \mu_2(\eta),
\end{equation*}
where $\mu_j(\eta)$ for group $j=1, 2$ is defined as,
\begin{align}
	\mu_j(\eta) = & \text{ Pr} (G_j \leq \eta) \label{equ:case_mar}\\
	= & \int \text{Pr} (G_j \leq \eta | \boldsymbol{x}) p(\boldsymbol{x}) d\boldsymbol{x}. \label{equ:case_cond}
\end{align}
Group $j=1$ includes placebo patients in this trial with C-reactive protein (CRP) at Week 56 larger than its median, while group $j=2$ includes the rest of patients. In specifying the marginal mean $\mu_j(\eta)$ of the group $j$ in (\ref{equ:case_mar}), $G_j$ is the level of glucose measured at Week 56 after baseline, and $\eta$ is a nuisance parameter. As shown later in this section, our analyses facilitate the process of choosing a specific value for the parameter $\mu(\eta)$ to ensure differentiation. In (\ref{equ:case_cond}), the conditional mean $c_j(\boldsymbol{x}; \eta) = \text{Pr} (G_j \leq \eta | \boldsymbol{x})$ is based on a covariate vector $\boldsymbol{x} = (x_1, x_2)$, where $x_1$ is the HbA1c (hemoglobin A1c) value and $x_2$ is the bilirubin value at Week 56. For each of the two covariates, we subtract its empirical mean from observed data and then divide it by empirical standard deviation to obtain standardized covariates. The distribution $p$ for $\boldsymbol{x}$ pertains to the population of interest in a new clinical trial, which can be different from the observed data. 

We follow Section \ref{sec:cond} of MME-IS to estimate the conditional mean $c_j(\boldsymbol{x}; \eta) = \text{Pr} (G_j \leq \eta | \boldsymbol{x})$ in (\ref{equ:case_cond}). Specifically, a generalized linear model with the logit link function is fitted on binary outcomes $\left\{I(G_{j, k}\leq \eta) \right\}_{k=1}^K$ with covariates $\left\{\boldsymbol{x}_k\right\}_{k=1}^K$. The number of internal knots $u$ is chosen as $6$ and the degree $d$ is $3$ for B-splines. Suppose that we are interested in a new clinical trial with a sample size of $200$ participants to evaluate the marginal mean $\mu(\eta)$. The associated targeted distribution $p$ of $\boldsymbol{x}$ in (\ref{equ:case_cond}) is considered as a multivariate normal distribution with a mean of $(0.5, -0.5)$ and a standard deviation of $0.8$. 

\begin{figure}[h]
		\centering
		\includegraphics[width=0.6\linewidth]{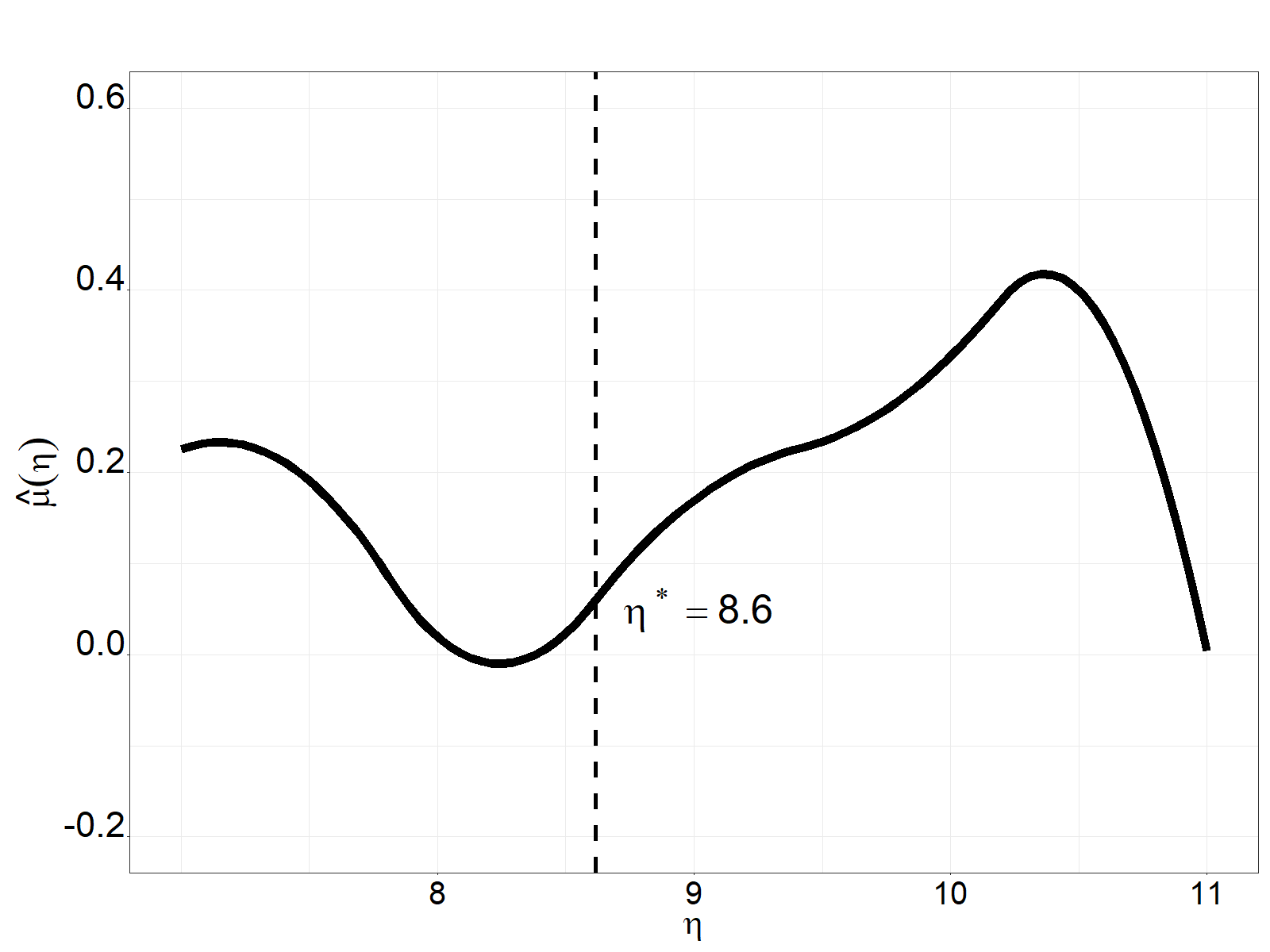}
		\caption{The estimated marginal mean $\widehat{\mu}(\eta)$ based on MME-IS. The value $\eta^* = 8.6$ with the largest derivative is highlighted.}
		\label{fig:case_y}
\end{figure}

\begin{figure}[h]
		\centering
		\includegraphics[width=0.6\linewidth]{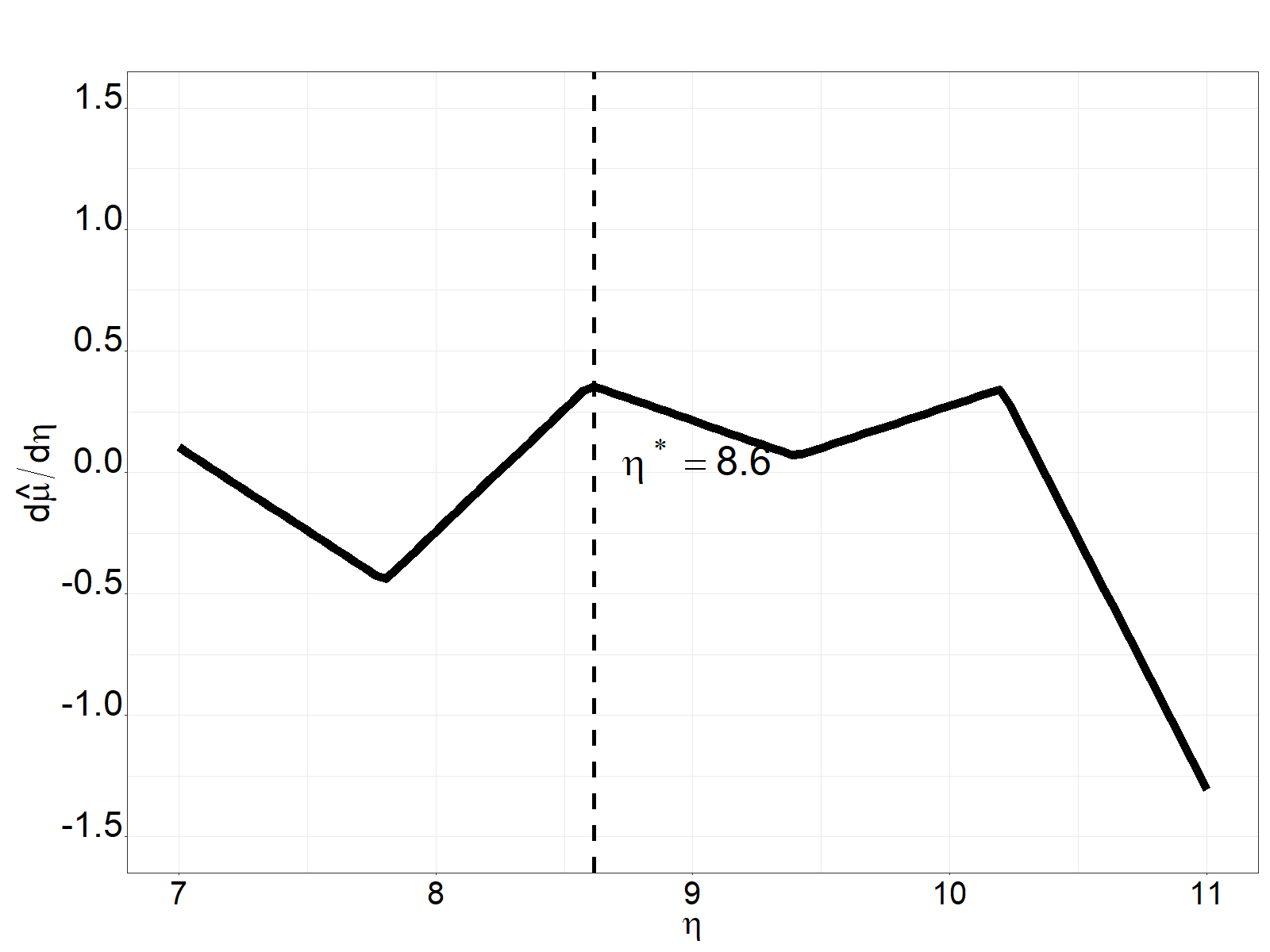}
		\caption{The derivative $d\widehat{\mu} / d\eta$.}
		\label{fig:case_der}
\end{figure}

There are $100$ varying $\eta$ values generated based on a regular sequence from $7$ to $11$. We compute $\widehat{\mu}_1(\eta)$ and $\widehat{\mu}_2(\eta)$ for each group based on MME-IS in Algorithm \ref{alg_METAL}. Then we calculate $\widehat{\mu}(\eta) = \widehat{\mu}_1(\eta) - \widehat{\mu}_2(\eta)$, and visualize it in Figure \ref{fig:case_y}. Its slope is the largest at $\eta^* = 8.6$ based on Figure \ref{fig:case_der} of the derivative $d\widehat{\mu} / d\eta$. This cutoff value $\eta^*$ is of special interest to define $\widehat{\mu}(\eta)$ in (\ref{equ:case_mar}) , because it offers the highest sensitivity to differentiate between responders and non-responders. Motivated by this numerical finding, the study team can incorporate other domain knowledge to determine a proper value of $\eta$, and further develop a novel clinically meaningful endpoint based on glucose to evaluate the efficacy of new treatments in weight management. In the general two-group comparison problem, a similar strategy is usually adopted to find the optimal threshold with the largest separation between the curves of the two groups \citep{mcleod2011interpreting, falk2014cumulative}.

\section{Discussion}
\label{sec:disc}

Our proposed MME-IS (Marginal Mean Estimation via Importance Sampling) method is able to improve the estimation of both the conditional mean and the marginal mean. For the conditional mean approximation, MME-IS leverages a working model with B-splines to make the process robust to potential model mis-specification. This framework is general in the sense that other estimation or approximation methods can be leveraged, with more discussion in Section \ref{sec:sim_cond}. On the marginal mean estimation, MME-IS employs importance sampling to reduce variance while also ensuring accuracy. Overall, MME-IS is an appealing option to estimate a certain parameter of interest that is aligned with the scientific question of interest. 

For the targeted population $p(\boldsymbol{x})$ of the marginal mean in Section \ref{sec:mar}, MME-IS, Direct Sampling (DS) and other methods can naturally accommodate it to be different from the population to generate data $\left\{\boldsymbol{x}_k \right\}_{k=1}^K$ in Section \ref{sec:cond} when informing the conditional mean. This feature is important to anchor the marginal mean estimator accurately on the targeted population, and is able to assess the generalizability of scientific findings. However, these two populations should not be markedly different from each other, because some strong extrapolation assumptions may be violated in real applications. Otherwise, more reliable and relevant data sources are needed to approximate the marginal mean.  

There are some future extensions or variants based on the proposed MME-IS. First of all, covariates $\boldsymbol{x}$ in this work are selected based on clinical or domain knowledge to predict the conditional mean. Additional variable selection methods are to be investigated to improve estimations for both the conditional mean and the marginal mean. Moreover, other efficient sampling methods, such as adaptive importance sampling \citep{au1999new}, can be utilized in this framework. 

\section*{Acknowledgments}

The authors thank the Editor, Associate Editor, Reproducibility Editor, and reviewers for helping us significantly improve this article.

\section*{Supplementary Materials}

The R code to replicate results in Section \ref{sec:sim} is available at \url{https://github.com/tian-yu-zhan/MME-IS}. Data in Section \ref{sec:real} require approval by TransCelerate. Once the data are acquired, the authors will share the R code for this section.  

\section*{Data Availability}

Data in Section \ref{sec:real} were obtained through TransCelerate Biopharma Inc.’s Historical Trial Data (HTD) Sharing Initiative, hosted on TransCelerate’s DataCelerate platform. Contributing companies include: AbbVie, Inc., Amgen, Inc., Astellas Pharma Global Development, Inc., AstraZeneca AB, Boehringer Ingelheim International GmbH, Bristol Myers Squibb Company, EMD Serono Research \& Development Institute, Inc., Genentech, Inc., GlaxoSmithKline LLC, Eli Lilly and Co., Janssen Research \& Development, LLC, Novartis Pharma AG, Novo Nordisk A/S, Pfizer Inc., Sanofi USA, Shionogi \& Co., Ltd., and UCB Biosciences GmbH.

\section*{Funding Statement}

The authors receive no financial support for the development of this article.

\section*{Conflict of Interest}

The authors declare that they have no conflicts of interest.

\section*{Ethical Statement}

For Section \ref{sec:real}, we do not analyze patient-level demographic information and do not disclose the trial sponsor's name to ensure the confidentiality of patient information.

\bibliographystyle{Chicago}

\bibliography{In_ref}

\newpage
\phantom{aaaa}
\end{document}